\documentclass[11pt,a4paper]{article}
\usepackage[T1]{fontenc}
\usepackage{lmodern}
\usepackage{amsmath,amssymb,amsthm}
\usepackage[a4paper,margin=28mm,top=24mm,bottom=25mm]{geometry}
\usepackage{microtype,tikz}
\usepackage[hidelinks]{hyperref}
\hypersetup{pdftitle={Counting distinct trees displayed by a tree-child network},pdfauthor={Miquel Pons Viver}}
\newtheorem{theorem}{Theorem}[section]
\newtheorem{proposition}[theorem]{Proposition}
\newtheorem{lemma}[theorem]{Lemma}
\newtheorem{corollary}[theorem]{Corollary}
\newcommand{\sharpP}{\mathord{\#}\mathrm{P}}
\newcommand{\Perm}{\mathcal{P}}
\newcommand{\ind}{\mathcal{I}}
\newcommand{\doi}[1]{\href{https://doi.org/#1}{\nolinkurl{#1}}}
\begin{document}
\begin{center}
{\LARGE\bfseries 
Counting distinct trees displayed by a\linebreak[4]
tree-child network is \#P-complete\par}
\medskip
{\large Miquel Pons Viver\par}
\end{center}

\begin{abstract}
We prove that counting the distinct rooted binary phylogenetic trees displayed by a binary tree-child network is $\sharpP$-complete under polynomial-time Turing reductions. Hardness holds even for networks with no underlying triangles, with $n$ leaves and $n-1$ reticulations, each having a leaf as its child. Every tree displayed by the constructed networks is a caterpillar. In this family, choosing one incoming arc at each reticulation amounts to choosing one occurrence of each letter in a double-occurrence word. The distinct displayed trees are exactly the distinct permutations obtained in this way. We encode a graph in such a word and recover its number of independent sets from a single tree count by a modular calculation.
\end{abstract}

\section{Introduction}

A rooted phylogenetic network displays a collection of trees on the same set of taxa.
Several choices of incoming arcs can produce the same labelled topology. This distinction matters even when the network is tree-child, so that every internal vertex has a child of indegree one. Testing whether a specified tree is displayed by a binary tree-child network takes polynomial time~\cite{vISS}. The counting problem exhibits two extremes. A normal binary network with $r$ reticulations displays exactly $2^r$ trees, whereas tree-child networks with arbitrarily many reticulations can display just one~\cite{SW}. Murakami and Semple showed that the maximum number of distinct trees displayed by a binary tree-child network with $n\ge 2$ leaves is $2^{n-1}-1$~\cite{MS}. We consider the cost of computing the number for a given network.

Linz, St.\ John and Semple established hardness for unrestricted binary networks~\cite{LSS}. Basire obtained an exact inclusion--exclusion formula for tree-child networks and left open whether the count can be evaluated in polynomial time~\cite[Theorem~4.3 and Chapter~5]{Basire}. Semple and Wicke proved sharp lower bounds when the underlying undirected graph contains no triangle and asked whether counting on tree-child networks is $\sharpP$-complete~\cite[Section~5]{SW}. We answer this question.

\begin{theorem}\label{thm:main}
Counting distinct rooted binary phylogenetic trees displayed by a binary tree-child network on $X$ is $\sharpP$-complete under polynomial-time Turing reductions. This remains true for triangle-free networks with $|X|-1$ reticulations, each having a leaf as its child, in which every displayed tree is a caterpillar. Here triangle-free refers to the underlying undirected graph.
\end{theorem}

The hard instances have a single root-to-leaf path containing both parents of every reticulation. Along that path, the two parents of each reticulation give a symbol with two occurrences. The key step is to count the different orders that survive when one occurrence of each symbol is retained. A polynomial-time algorithm for this family would compute every $\sharpP$ function in polynomial time.

\section{From double-occurrence words to displayed trees}\label{sec:network}

We use planted networks. The plant has indegree zero and outdegree one. Every other vertex is a leaf of degrees $(1,0)$, a tree vertex of degrees $(1,2)$, or a reticulation of degrees $(2,1)$. The digraph is finite, simple and acyclic, and every vertex is reachable from the plant. Leaves are bijectively labelled by $X$. A tree has no reticulations. Children are unordered, and isomorphisms preserve the leaf labels. The planted and binary-root conventions agree after deleting the plant and its outgoing arc.

A network displays a binary tree on $X$ if it contains a subdivision of that tree with the same leaf labels. Equivalently, one can retain one incoming arc at every reticulation, take the union of the paths from the plant to the labelled leaves, and suppress vertices of indegree and outdegree one. We call the choice of incoming arcs a \emph{switching} and write $D(N)$ for the number of distinct trees obtained. A rooted caterpillar has a root-to-leaf path containing every branching vertex.

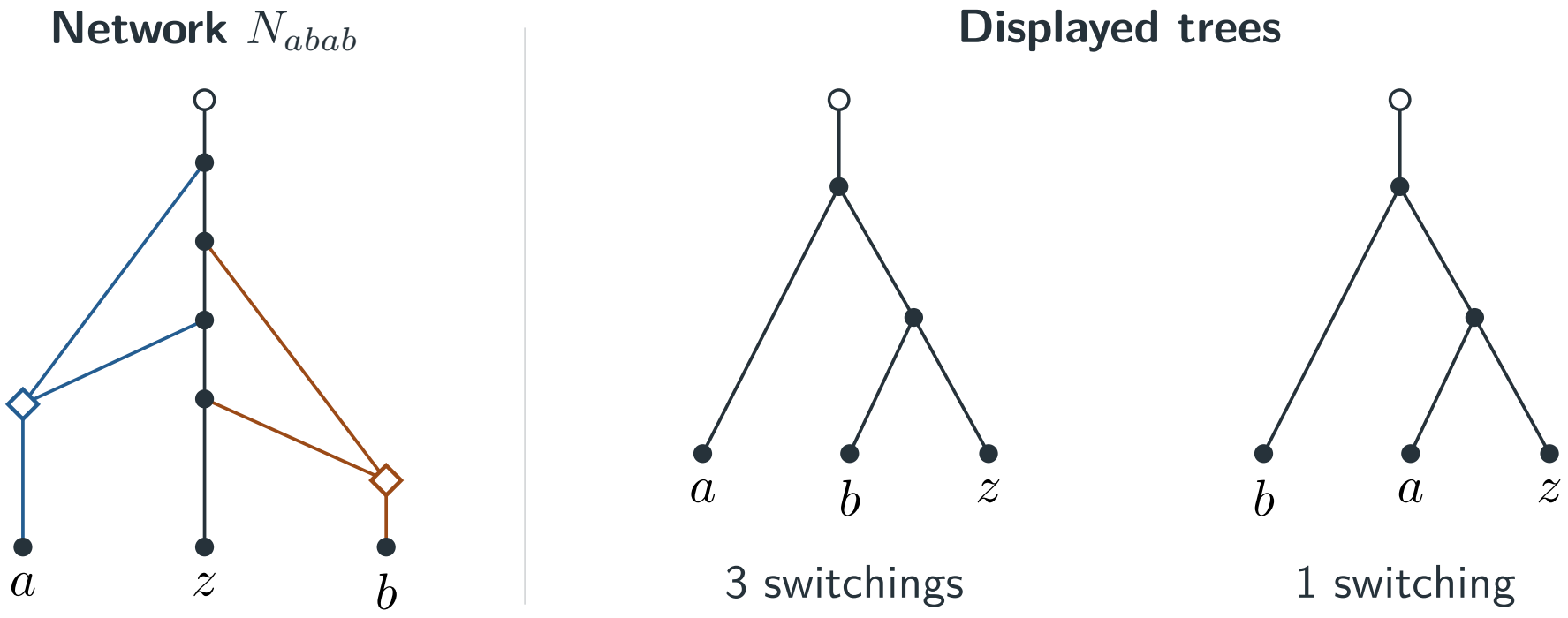
\begin{figure}[htbp]
\centering
\begingroup
\definecolor{displayink}{HTML}{26323A}
\definecolor{displayblue}{HTML}{245D91}
\definecolor{displayochre}{HTML}{9B4A17}
\begin{tikzpicture}[
  x=1cm,y=1cm,
  edge/.style={draw=displayink,line width=.70pt,line cap=round},
  site/.style={circle,fill=displayink,inner sep=0pt,minimum size=4pt},
  plant/.style={circle,draw=displayink,fill=white,line width=.65pt,
    inner sep=0pt,minimum size=4.2pt},
  leaf label/.style={anchor=north,inner sep=0pt,yshift=-5.4pt,font=\normalsize},
  heading/.style={font=\sffamily\small\bfseries,text=displayink,inner sep=0pt},
  multiplicity/.style={font=\sffamily\small,text=displayink,inner sep=0pt},
]
  \node[heading] at (1.90,4.35) {Network $N_{abab}$};
  \node[heading] at (8.75,4.35) {Displayed trees};
  \draw[draw=displayink!19,line width=.45pt] (4.30,.05)--(4.30,4.37);

  \coordinate (stem) at (1.90,3.83);
  \coordinate (p1) at (1.90,3.36);
  \coordinate (p2) at (1.90,2.77);
  \coordinate (p3) at (1.90,2.18);
  \coordinate (p4) at (1.90,1.59);
  \coordinate (ra) at (.54,1.55);
  \coordinate (rb) at (3.26,.98);
  \coordinate (a) at (.54,.48);
  \coordinate (b) at (3.26,.48);
  \coordinate (z) at (1.90,.48);
  \draw[edge] (stem)--(z);
  \draw[edge,draw=displayblue] (p1)--(ra)--(p3) (ra)--(a);
  \draw[edge,draw=displayochre] (p2)--(rb)--(p4) (rb)--(b);
  \node[plant] at (stem) {};
  \foreach \v in {p1,p2,p3,p4,a,b,z} {\node[site] at (\v) {};}
  \foreach \point/\ink in {ra/displayblue,rb/displayochre} {
    \node[rectangle,rotate=45,draw=\ink,fill=white,line width=.85pt,
      inner sep=0pt,minimum size=4.5pt] at (\point) {};
  }
  \foreach \taxon in {a,b,z} {\node[leaf label] at (\taxon) {$\taxon$};}

  \foreach \offset/\first/\second/\displaycount in {6.65/a/b/3,10.85/b/a/1} {
    \begin{scope}[xshift=\offset cm]
      \coordinate (rho) at (0,3.83);
      \coordinate (f) at (0,3.18);
      \coordinate (g) at (.56,2.20);
      \coordinate (l) at (-1.02,1.18);
      \coordinate (m) at (.08,1.18);
      \coordinate (r) at (1.12,1.18);
      \draw[edge] (rho)--(f)--(l) (f)--(g)--(m) (g)--(r);
      \node[plant] at (rho) {};
      \foreach \v in {f,g,l,m,r} {\node[site] at (\v) {};}
      \node[leaf label] at (l) {$\first$};
      \node[leaf label] at (m) {$\second$};
      \node[leaf label] at (r) {$z$};
      \ifnum\displaycount=1
        \node[multiplicity] at (.04,.19) {1 switching};
      \else
        \node[multiplicity] at (.04,.19) {3 switchings};
      \fi
    \end{scope}
  }
\end{tikzpicture}
\endgroup
\caption{The network for $U=abab$ and its two displayed trees. Open circles are plants, diamonds are reticulations, and arcs run downwards. Reading the leaves along the path to $z$ gives $ab$ for three switchings and $ba$ for one.}
\label{fig:word-model}
\end{figure}

A \emph{double-occurrence word} contains each symbol of its alphabet exactly twice. Let $U=u_1\cdots u_{2r}$ be such a word on an alphabet $A$ of size $r\ge1$. Write $\Perm(U)$ for the set of permutations of $A$ that occur as subsequences of $U$, and $C(U)=|\Perm(U)|$. For an additional label $z\notin A$, construct $N_U$ from the path
\[
  \rho,p_1,\ldots,p_{2r},z,
\]
directed from the plant $\rho$ to the leaf $z$. For each $a\in A$ with positions $i<j$, add a reticulation with parents $p_i,p_j$ and give it the single child $a$, a new leaf. Each $p_i$ has a child of indegree one on the path. Thus $N_U$ is binary and tree-child. It has $r$ reticulations and $r+1$ leaves. This is the maximum reticulation count for its leaf set. Indeed, deleting all reticulation inputs in any tree-child network yields one rooted tree for the plant and one for each reticulation. Every component contains an original leaf, reached by following children of indegree one. The networks $N_U$ belong to the \emph{one-component} class of Cardona and Zhang~\cite{CZ}, since each reticulation has a leaf child. Figure~\ref{fig:word-model} illustrates how four switchings give two distinct trees.

\begin{lemma}\label{lem:read}
The displayed trees of $N_U$ are in bijection with $\Perm(U)$. In particular, $D(N_U)=C(U)$. The underlying undirected graph of $N_U$ is triangle-free if and only if $u_i\ne u_{i+1}$ for every $1\le i<2r$.
\end{lemma}
\begin{proof}
A switching selects one of the two positions of each symbol. Only the selected positions remain as branching vertices on the path to $z$ after suppression. At each such vertex the side branch leads to the leaf carrying the selected symbol. Reading these leaves from the plant to $z$ gives the symbols in the order of their selected positions. The labelled tree determines this reading even in the final cherry, where $z$ identifies its sibling as the last symbol. Conversely, every permutation in $\Perm(U)$ has a selection of positions and determines its caterpillar uniquely. Thus selections give the same displayed tree exactly when they spell the same permutation.

A triangle cannot be confined to the path, and it cannot contain a leaf. It must therefore consist of one reticulation and its two parents, joined by a path edge. This happens precisely when the two occurrences of its symbol are consecutive.
\end{proof}

\section{Encoding independent sets}\label{sec:reduction}

Let $G=(V,E)$ be a simple graph with $h\ge2$ vertices and $m$ edges. Write $\ind(G)$ for its family of independent vertex sets, including the empty set. We will recover $|\ind(G)|$ from a single value of $C$. Counting independent sets is $\sharpP$-hard even on bipartite graphs, since complementation bijects them with the vertex covers counted by Provan and Ball~\cite{PB}.

Fix an ordering of $V$ and put $d=h-1$. Associate a distinct symbol to each edge. At each vertex $v$, form a list $L_v$ of $d$ symbols consisting of its incident edges and $d-\deg(v)$ new symbols private to $v$. Define $F$ to be the list of all private symbols. The orders of the lists and of $F$ may be fixed arbitrarily. We call the edge and private symbols \emph{markers}. There are
\begin{equation}\label{eq:markers}
 M=m+\sum_{v\in V}(d-\deg(v))=hd-m
\end{equation}
different markers. Write one block $b_v L_v b_v s_v s_v$ for each vertex, in vertex order, and append $F$ after the final block. Here the letters $b_v,s_v$ are fresh and distinct for every vertex. Denote the resulting word by $U_G$. Every edge marker occurs in the two blocks of its endpoints, and each private marker occurs in its block and in $F$. Thus every letter occurs exactly twice.

\begin{proposition}\label{prop:count}
For the word $U_G$ constructed above,
\begin{equation}\label{eq:polynomial}
 2^m C(U_G)
    =\sum_{S\in\ind(G)}(-1)^{|S|}(2^h)^{h-|S|}.
\end{equation}
Consequently, $|\ind(G)|$ is the least nonnegative residue of $(-1)^h2^m C(U_G)$ modulo $2^h+1$.
\end{proposition}

\begin{proof}
Let $\omega$ choose one occurrence of each of the $M$ markers. Call a block occupied if it receives at least one selected marker. Every completed permutation contains the delimiter $s_v$ at the end of block $v$ and has a well-defined suffix after the last delimiter. These delimiters specify the block or suffix containing each marker. As its two occurrences lie in different regions, the permutation determines $\omega$ uniquely.

For a fixed $\omega$, the selected markers in each region have a prescribed order. In an occupied block, the two choices for $b_v$ place it before or after a nonempty list and therefore give two distinct orders. In an empty block both choices give the same order. Either choice for $s_v$ inserts it in the same position. Since the choices in different blocks are independent, their contributions multiply. Writing $E_v(\omega)$ for the indicator that block $v$ is empty, we obtain
\begin{equation}\label{eq:product}
 C(U_G)=\sum_{\omega}\prod_{v\in V}\bigl(2-E_v(\omega)\bigr).
\end{equation}

For $S\subseteq V$, consider assignments leaving all blocks in $S$ empty. An edge within $S$ makes such an assignment impossible. If $S$ is independent, its lists contain $d|S|$ distinct markers. Each must use its occurrence outside $S$, and all remaining markers have two choices. There are exactly $2^{M-d|S|}$ such assignments. Expanding~\eqref{eq:product} now gives
\[
 C(U_G)
   =\sum_{S\in\ind(G)}(-1)^{|S|}\,2^{h-|S|}\,2^{M-d|S|}.
\]
Substituting $M=h(h-1)-m$ proves~\eqref{eq:polynomial}. Modulo $2^h+1$, every summand on its right equals $(-1)^h$. Since $1\le |\ind(G)|\le 2^h$, taking the least nonnegative residue gives the exact answer.
\end{proof}

For example, if $G$ is a single edge $e$ joining vertices $1$ and $2$, the word is
\[
 U_G=(b_1\,e\,b_1\,s_1\,s_1)\,(b_2\,e\,b_2\,s_2\,s_2),
\]
where parentheses only delimit blocks. The selected occurrence of $e$ occupies exactly one block. The two choices of block and the two positions of its $b_v$ give $C(U_G)=4$. The residue of $2\cdot4$ modulo $5$ is $3$, counting the empty set and the two singletons.

\begin{lemma}\label{lem:sep}
There is a double-occurrence word $U_G^*$ with no equal consecutive letters and
$C(U_G^*)=2^h C(U_G)$.
\end{lemma}
\begin{proof}
Replace each delimiter $s_vs_v$ by $s_vt_vs_vt_v$, with all $t_v$ fresh. Every selection now reads either $s_vt_v$ or $t_vs_v$ in that interval. Both orders occur, and the labels form a consecutive pair in every resulting permutation. Deleting the $t_v$ recovers a permutation from $U_G$. Conversely every such permutation can realize either order independently at each of its $h$ delimiters. This proves the factor $2^h$.

The two copies of $b_v$ are separated by a list of length $d\ge1$. Edge markers occur in different blocks, each private marker has a delimiter between its occurrences, and the suffix $F$ has no repeated symbols. Together with the alternating delimiters this excludes all equal consecutive letters.
\end{proof}

\begin{proof}[Proof of Theorem~\ref{thm:main}]
Given $G$, construct the network $N_{U_G^*}$. Lemmas~\ref{lem:read} and~\ref{lem:sep} show that it has all the asserted restrictions and that division of its tree count by $2^h$ gives $C(U_G)$. Proposition~\ref{prop:count} then recovers the number of independent sets. The construction uses $O(h^2)$ letters and vertices, with $O(\log h)$ bits per label. Its output count has $O(h^2)$ bits, since it is at most the number of switchings. The division, shift and residue computation all take polynomial time. Graphs on fewer than two vertices can be counted directly.

For membership in $\sharpP$, fix a total order on the input leaf labels. Guess a candidate rooted binary tree in prefix notation with each pair of children ordered by least descendant label. Leaf indices have fixed width, and leaf and internal tokens have distinct tags. A candidate on $|X|$ leaves has a fixed number of tokens of each kind. Reject malformed encodings, repeated or missing leaves, and violations of the child order. Each labelled topology has exactly one such encoding. Run the polynomial-time tree containment algorithm for binary tree-child networks~\cite{vISS} and accept precisely when it displays the candidate. This gives one accepting computation per distinct displayed tree.
\end{proof}

\section{The count in word form}\label{sec:words}

\begin{corollary}\label{cor:words}
Counting the distinct permutations occurring as subsequences of a double-occurrence word is $\sharpP$-complete under polynomial-time Turing reductions, even for words with no equal consecutive letters.
\end{corollary}
\begin{proof}
Proposition~\ref{prop:count} and Lemma~\ref{lem:sep} give hardness. For membership, guess a permutation as a list of fixed-width symbol indices, reject invalid lists, and check by a left-to-right scan that the list is a subsequence of the input word. Each accepted list represents one permutation.
\end{proof}

\newpage
\noindent\textbf{Augmented Pons--Batle codes.} The encoding of~\cite{MP} associates a network with a word in the class of Pons and Batle~\cite{PonsBatle} and an ordered tuple of distinct leaf labels. At maximal reticulation this encoding uses the word of Fuchs, Yu and Zhang~\cite[Proposition~2]{FYZ}. Fuchs, Liu and Yu observed that for a maximal one-component network all third occurrences in that encoding lie at the end~\cite[Section~3]{FLY}. On $N_U$ the precise word is
\begin{equation}\label{eq:pb}
 \widehat U\,1\,2\cdots r,
\end{equation}
where $\widehat U$ renames the letters of $U$ by their order of second occurrence. Indeed the root path reads both parents of each reticulation, assigning its index at the second encounter. Each remaining path goes directly from a reticulation to its leaf, so opening these paths writes the third occurrences in index order~\cite[Section~5.1]{MP}. The annotation lists the original taxon of each symbol in the same order.

Relabel those taxa $1,\ldots,r$ by their assigned indices and give $z$ the label $r+1$. This global bijection on labels preserves the number of displayed trees and makes the annotation $(1,\ldots,r)$. Thus computing the tree count from an augmented Pons--Batle code is already $\sharpP$-complete on the explicit family~\eqref{eq:pb} with this fixed annotation. The prefix recovers the double-occurrence word up to relabelling, so the verifier of Corollary~\ref{cor:words} gives membership on this family. The construction uses only the maximal-reticulation boundary of the network encoding.

\end{document}